\documentclass[conference]{IEEEtran}
\usepackage{amsmath,amssymb,bm}
\usepackage{graphicx}
\usepackage{booktabs}
\usepackage{cite}
\usepackage{algorithm}
\usepackage{algpseudocode}
\usepackage[hyphens]{url}
\usepackage{array}
\usepackage{dblfloatfix} 
\usepackage{placeins} 
\usepackage[hidelinks]{hyperref}
\hypersetup{pdfauthor={Muhammad Jazib, Ahmed Mustafa, Ayesha Mohsin, Sufyan Bin Shahid},pdftitle={Exact Delay EFIM and Cutting-Plane Peak-Sidelobe Control for OFDM-ISAC Power Allocation}}
\graphicspath{{figures/}}
\algnewcommand{\algorithmicinput}{\textbf{Input:}}
\algnewcommand{\INPUT}{\item[\algorithmicinput]}
\algnewcommand{\algorithmicoutput}{\textbf{Output:}}
\algnewcommand{\OUTPUT}{\item[\algorithmicoutput]}

\begin{document}

\title{Exact Delay EFIM and Cutting-Plane Peak-Sidelobe Control\\
for OFDM-ISAC Power Allocation}

\author{
\IEEEauthorblockN{
Muhammad Jazib, \textit{Student Member, IEEE},
Ahmed Mustafa$^{\dagger}$,
Ayesha Mohsin$^{\ddagger}$,
Sufyan Bin Shahid$^{\dagger}$
}
\IEEEauthorblockA{
$^{\dagger}$Department of Electrical Engineering,
PIEAS, Islamabad, Pakistan\\
$^{\ddagger}$School of Electrical Engineering and Computer Science (SEECS),
NUST, Islamabad, Pakistan\\[3pt]
Email: \{mjazib@go.olemiss.edu, bsme2234@pieas.edu.pk,
amohsin.bee24seecs@seecs.edu.pk, bsee2162@pieas.edu.pk\}
}
}

\maketitle

\begin{abstract}
Orthogonal frequency-division multiplexing (OFDM) integrated sensing and communication (ISAC) often allocates subcarrier power subject to a linear spectral-moment metric \(S(P)=\sum f_k^2 P_k\). That metric is proportional to the \emph{known-amplitude} delay Fisher information. When the complex target reflectivity is an unknown nuisance, the relevant quantity is the Schur-complement effective Fisher information (EFIM) \(G(P)=S_2-S_1^2/S_0\), i.e., the power-weighted frequency \emph{variance}. Communication-driven spectral asymmetry therefore makes uncentered \(S_2\) an optimistic ranging-feasibility proxy. On 500 exponential-PDP tapped-delay-line (TDL) channels the mean unknown-versus-known mismatch is \(0.73\%\) (median \(0.012\%\)). Under a controlled spectral tilt it grows from \(0.04\%\) to \(20\%\). An independent evaluator finds that a conventional \(S_2\) solver which \emph{claims} a ranging target misses the unknown-amplitude information by more than \(1\%\) in \(11.2\%\) of channels, whereas an exact-EFIM constraint never does, at a mean rate loss of \(0.028\%\). Sampled-grid peak-sidelobe (PSL) second-order cones still violate an independent dense delay grid in \(5.5\%\) of solves; a cutting-plane loop removes those violations (\(0\%\), \(1.05\) iterations). The proposed convex program therefore corrects a modeling optimism without a material rate penalty.
\end{abstract}


\section{Introduction}

Sixth-generation air interfaces are expected to \emph{sense} as well as communicate on the same OFDM waveform and the same power budget~\cite{Liu2022JSAC,LiuSPM2023,Liu2022COMST,trinidad2026fundamentallimits1bitisac}. A dual-function transmitter must then allocate subcarrier powers \(\{P_k\}\) so that the user rate stays competitive, a delay/ranging requirement is met, and the delay-domain ambiguity remains acceptable\cite{Zhang_2026}.

A large body of OFDM-ISAC and dual-function radar-communication work answers that question with a \emph{linear} sensing surrogate \(S(P)=\sum_k w_k P_k\), typically \(w_k=f_k^2\)~\cite{HuangICC2023,WeiTCOM2024,Hua2023}. The surrogate is proportional to the known-amplitude delay Fisher information (the uncentered second spectral moment); it is a linear constraint and yields a convex rate maximization with a total-power budget and a peak spectral cap. When the complex reflection coefficient \(\beta\) is treated as known, that modeling choice is exact up to a positive scale \(C_\beta\).

In a monostatic snapshot, however, \(\beta\) is rarely known \emph{a priori}. After eliminating the complex amplitude as a nuisance, the delay information collapses to the \emph{centered} second moment
with spectral centroid \(\bar f_P=(\sum_k P_k f_k)/\sum_k P_k\)~\cite{LiuTSP2022,XiongTIT2023}. Thus \(G(P)\le S_2(P)\), with equality if and only if \(\bar f_P=0\). Water-filling and other communication-driven allocations are \emph{not} symmetric ~\cite{11664308,pakravan2026jointpinchingantennapositionpower}about DC on a frequency-selective channel. Constraining \(S(P)\) can therefore certify a ranging Cram\'{e}r--Rao bound (CRB) that the unknown-amplitude model does not attain.

Our work an operational question: when \(\beta\) is unknown, does a conventional uncentered \(S_2\) constraint mis-characterise delay-sensing feasibility under communication-driven OFDM power, and can the exact EFIM plus direct ambiguity control correct that mis-characterisation without sacrificing rate

We handled it with a convex solver and an \emph{independent} physical evaluator. The evaluator always scores (i)~the unknown-amplitude delay EFIM and (ii)~PSL on a dense delay grid that was \emph{not} used as a constraint. A method may \emph{claim} whatever it constrained; it may not report that claim as the physical result. No unreproduced numerical curve from another published allocator is plotted.

\textbf{Contributions.}
\begin{enumerate}
\item \textbf{Modeling gap, quantified rather than assumed.}
We report \(\varepsilon_J=100(J_{\mathrm{known}}-J_{\mathrm{unk}})/J_{\mathrm{known}}\) on natural TDL channels and on a controlled spectral tilt. Typical indoor TDL mismatch is small (mean \(0.73\%\), median \(0.012\%\) over \(500\) draws) but systematically tied to centroid displacement (Pearson \(r=0.92\), Spearman \(\rho=1\)). The mismatch becomes large only when the spectrum is strongly tilted (\(20\%\) at synthetic tilt \(a=6\)). We do \emph{not} claim that everyday indoor TDL breaks \(S_2\) by several percent.
\item \textbf{Fair physical target and exact-EFIM program.}
Every compared method is given the same unknown-amplitude requirement \(\Gamma_J\). The conventional solver still maximises rate subject to \(S(P)\ge\Gamma_J/C_\beta\). The proposed solver constrains \(J_{\mathrm{unk}}(P)\ge\Gamma_J\) with a convex quadratic-over-linear representation. Replacing \(S_2\) by the exact EFIM removes \emph{material} false ranging-feasibility (\(11.2\%\to 0\%\) at a \(1\%\) FIM shortfall) at a mean rate cost of \(0.028\%\).
\item \textbf{Sampled PSL is not a dense-grid certificate.}
Peak-sidelobe constraints on a moderate delay grid are second-order cones (SOCs), as in convex ISAC beamforming and CRB programs~\cite{Hua2023,LiuTSP2022}. They do not dominate the continuous delay axis. On \(200\) TDL channels, exact-EFIM allocations with sampled PSL violate an independent dense grid in \(5.5\%\) of solves (\(11.5\%\) for conventional \(S_2\)+PSL). A cutting-plane loop that adds the worst dense-grid violator meets the dense request in all feasible cases (\(0\%\) residual violation, \(1.05\) iterations).
\end{enumerate}

The proposed method is exact unknown-amplitude delay EFIM plus cutting-plane dense-grid PSL. Dinkelbach-type energy-efficiency (EE) maximisation is used only as a standard fractional-programming solver under those constraints, as in energy-efficient ISAC beamforming; it is not a contribution~\cite{ZouTCOM2024}.

The rest of the paper is organised as follows. Section~\ref{sec:related} presents a literature survey of modeling error against OFDM-ISAC allocation, Fisher-information surrogates, and ambiguity control. Section~\ref{sec:model} states the snapshot model and the two delay metrics. Section~\ref{sec:method} states the fair physical target, the conventional and proposed programs, and the independent evaluator. Section~\ref{sec:results} reports the Monte Carlo, the controlled-tilt mechanism, false ranging-feasibility, dense-grid PSL, and the rate--ranging frontier. Section~\ref{sec:conc} concludes.

\section{Related Work}
\label{sec:related}
Using OFDM for ranging as well as communications is now standard in ISAC: the frequency-domain snapshot \(y_k=\beta x_k e^{-j2\pi f_k\tau}+n_k\) is a dual-use observation~\cite{HuangICC2023,WeiTCOM2024}. Surveys emphasise that the \emph{same} power, bandwidth and hardware serve both functions, so resource allocation not only receiver processing sets the operating point~\cite{Liu2022JSAC,LiuSPM2023,Liu2022COMST}. Dual-function MIMO designs extend the idea to spatial degrees of freedom~\cite{Hua2023,Yuan2022}. We study the static OFDM snapshot one transmitter, one user, one point target, no clutter in order to isolate the spectral-moment modeling error.
Delay accuracy is governed by Fisher information. For a known complex amplitude the delay FIM is proportional to \(\sum_k f_k^2 P_k\), i.e., to the uncentered second moment of the power spectrum (mean-square bandwidth)~\cite{LiuTSP2022,Liu2022COMST}. OFDM-ISAC allocators therefore commonly impose \(S(P)\ge\Gamma_S\) or a CRB/RMSE threshold derived from that linear metric~\cite{HuangICC2023,Hua2023,WeiTCOM2024}. Communication-optimal water-filling remains the rate-only benchmark on the same OFDM band~\cite{HuangICC2023}.

When \(\beta\) is unknown, the parameter is \((\tau,\Re\beta,\Im\beta)\) and the delay information is the Schur complement of the FIM\cite{li2015schurcomplementbaseddomain}, following standard ISAC CRB practice with unknown nuisance parameters~\cite{LiuTSP2022,XiongTIT2023}. The kernel \(G(P)\) is concave (quadratic-over-linear), so \(G(P)\ge\Gamma\) is still convex; it is simply not the constraint that \(S(P)\ge\Gamma\) enforces unless \(\bar f_P=0\). Surveys acknowledge unknown RCS in \emph{bounds}~\cite{Liu2022COMST}, but allocation studies frequently retain linear \(S_2\) (or a known-amplitude CRB) as the optimiser's sensing constraint. The distinction between what the optimiser claims and what an unknown-amplitude evaluator measures is rarely reported.

A range CRB does not control delay-domain sidelobes~\cite{mazahir2026detectionawareratecrbcharacterizationresource,11161907}. The relevant object is the power-spectrum delay response \(A(\tau)=\sum_k P_k e^{j2\pi f_k\tau}\), whose sidelobes are known to impair OFDM-ISAC detection~\cite{DuTSP2024}. A peak-sidelobe inequality \(\lvert A(\tau_m)\rvert\le\rho\sum_k P_k\) on a finite grid is a family of SOCs~\cite{Hua2023}. It is an \emph{inner} approximation of a continuous-delay specification: a sampled-grid primal can miss a sidelobe between grid points. Peak spectral caps \(P_k\le P_{\mathrm{peak}}\) are a PSL \emph{proxy}, not a PSL constraint. We tighten the sampled inner approximation by successive constraint generation on an independent dense delay grid and never label sampled-grid success as dense-grid feasibility.

Fractional programs \(\max R(P)/P_{\mathrm{sys}}(P)\) are solved by Dinkelbach-type iterations as in energy-efficient ISAC beamforming~\cite{ZouTCOM2024}. Under exact EFIM and cutting-plane PSL, that solver changes EE by \(+27.9\%\) and rate by \(-16.6\%\) versus max-rate on a \(12\)-channel frontier. We report that number once. We do not treat EE as a contribution.
The gap  is whether an unknown-amplitude delay EFIM, evaluated on the communication-driven allocation a water-filling-like solver actually returns, changes that solver's feasibility conclusion. The question is empirical and allocation-dependent. Two errors can coincide on the same waveform and must be scored separately: (i)~declaring ranging feasible from \(S_2\) rather than \(G(P)\); (ii)~declaring PSL feasible from a sampled SOC grid rather than from an independent dense grid. We avoid quoting a known-amplitude CRB after an \(S_2\) solve as unknown-RCS accuracy, and we avoid quoting sampled-grid PSL as dense-grid PSL.

\section{System Model and Sensing Metrics}
\label{sec:model}

\begin{figure*}[!t]
\centering
\includegraphics[width=0.94\textwidth]{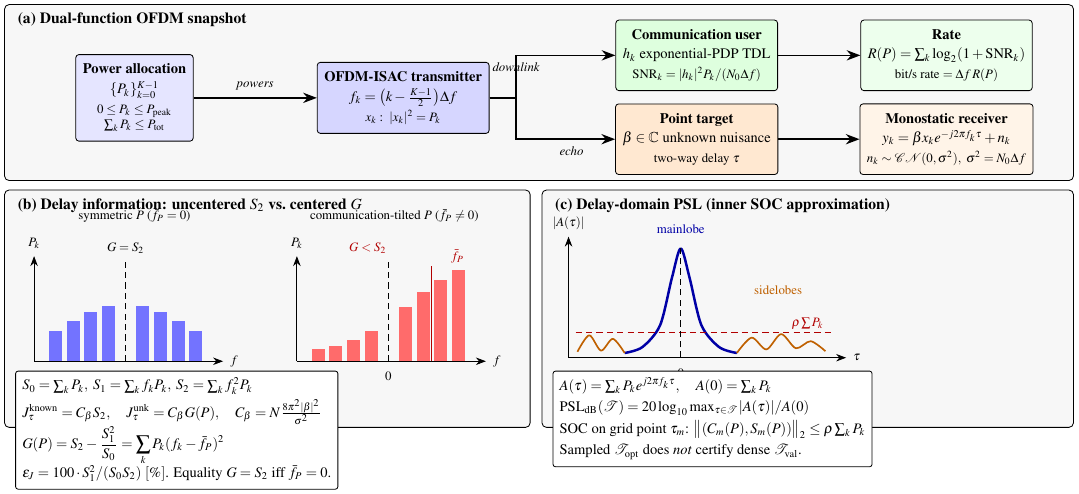}
\caption{OFDM-ISAC snapshot and the two sensing metrics.
(a)~A dual-function transmitter allocates \(\{P_k\}\) on centred subcarriers \(f_k\). The communication user sees rate \(R(P)\); the co-located radar observes \(y_k=\beta x_k e^{-j2\pi f_k\tau}+n_k\) with unknown complex amplitude \(\beta\).
(b)~Known-amplitude delay information is the uncentered moment \(S_2\); unknown-amplitude EFIM is the power-weighted variance \(G=S_2-S_1^2/S_0\). Communication-driven tilt makes \(\bar f_P\neq 0\) and \(G<S_2\).
(c)~Peak-sidelobe control is a family of second-order cones on \(A(\tau)\). A sampled grid \(\mathcal{T}_{\mathrm{opt}}\) is not a dense-grid certificate.}
\label{fig:sys}
\end{figure*}

\subsection{OFDM-ISAC Snapshot}
Fig.~\ref{fig:sys} summarises the snapshot. Consider \(K\) centred subcarriers \(f_k=\bigl(k-(K-1)/2\bigr)\Delta f\), \(k=0,\ldots,K-1\), with powers \(P=(P_0,\ldots,P_{K-1})^\top\) obeying
\begin{equation}
\label{eq:box}
0\le P_k\le P_{\mathrm{peak}},\qquad \sum_{k=0}^{K-1} P_k\le P_{\mathrm{tot}}.
\end{equation}
The communication user observes SNRs \(\mathrm{SNR}_k=\lvert h_k\rvert^2 P_k/(N_0\Delta f)\) and sum spectral throughput
\begin{equation}
R(P)=\sum_{k=0}^{K-1}\log_2\bigl(1+\mathrm{SNR}_k\bigr)
\end{equation}
(bit/s/Hz summed over subcarriers). The bit/s rate is \(\Delta f\,R(P)\). System power is \(P_{\mathrm{sys}}=P_{\mathrm{c}}+\sum_k P_k/\eta_{\mathrm{PA}}\) and EE is \(\Delta f\,R(P)/P_{\mathrm{sys}}\).

The sensing observation after \(N\) coherent symbols is
\begin{equation}
\label{eq:yk}
y_k=\beta\,x_k e^{-j2\pi f_k\tau}+n_k,
\quad \lvert x_k\rvert^2=P_k,
\quad n_k\sim\mathcal{CN}(0,\sigma^2),
\end{equation}
with \(\sigma^2=N_0\Delta f\). Here \(\tau\) is the two-way delay and \(\beta\in\mathbb{C}\) collects RCS, two-way path gain and processing constants. Range RMSE uses the monostatic map \(\mathrm{RMSE}_R=(c/2)\sqrt{\mathrm{CRB}_\tau}\) with \(\mathrm{CRB}_\tau=1/J_\tau\).

Natural experiments use an exponential-PDP TDL: uncorrelated complex-Gaussian taps with power \(\propto e^{-\tau_\ell/\tau_{\mathrm{rms}}}\), frequency response \(H(f)=\sum_\ell \alpha_\ell e^{-j2\pi f\tau_\ell}\), and \(h_k=\sqrt{G}\,H(f_k)\). The TDL is frequency-selective but is \emph{not} constructed with a sign-dependent spectral tilt. A separate mechanism experiment applies a synthetic logistic tilt of strength \(a\) to the subcarrier gains; that channel is not a 3GPP model.

\subsection{Known-Amplitude FIM versus Unknown-Amplitude EFIM}
With circularly symmetric noise \(\mathbb{E}[\lvert n_k\rvert^2]=\sigma^2\), the real-Gaussian Fisher formula contributes a factor \(2/\sigma^2\). For known \(\beta\) and parameter \(\theta=\tau\),
\begin{equation}
\label{eq:Jknown}
J_\tau^{\mathrm{known}}=C_\beta\sum_{k} f_k^2 P_k=C_\beta\,S_2(P),
\quad
C_\beta=N\frac{8\pi^2\lvert\beta\rvert^2}{\sigma^2}.
\end{equation}
For unknown \(\beta\), \(\theta=(\tau,\Re\beta,\Im\beta)\). The Schur complement of the FIM with respect to the amplitude block is~\cite{LiuTSP2022,XiongTIT2023}
\begin{equation}
\label{eq:Junk}
J_\tau^{\mathrm{unk}}=C_\beta\,G(P),\qquad G(P)=S_2(P)-\frac{S_1(P)^2}{S_0(P)},
\end{equation}
where \(S_0=\sum_k P_k\) and \(S_1=\sum_k f_k P_k\). Hence \(J_\tau^{\mathrm{unk}}\le J_\tau^{\mathrm{known}}\), with equality iff \(\bar f_P=0\). The relative mismatch is
\begin{equation}
\label{eq:eps}
\varepsilon_J=100\cdot\frac{J_\tau^{\mathrm{known}}-J_\tau^{\mathrm{unk}}}{J_\tau^{\mathrm{known}}}\quad[\%].
\end{equation}
Because \(S_1^2/S_0\) is quadratic-over-linear, \(G\) is concave and \(J_\tau^{\mathrm{unk}}(P)\ge\Gamma_J\) is a convex constraint after a standard DCP rewriting (frequencies scaled by \(\max_k\lvert f_k\rvert\)). Equivalently \(\varepsilon_J=S_1^2/(S_0 S_2)\) is the squared normalized first moment of the power-weighted frequencies: a property of allocation \emph{shape}, not affected by a global scale of \(P\) on a fixed support. \(S_2\) rewards power at large \(\lvert f_k\rvert\) even if that power is one-sided; \(G\) rewards spread about the allocation's own centroid. A water-filler that loads the stronger side of a frequency-selective band therefore inflates \(S_2\) relative to \(G\).We treat \(G(P)\) as the constraint the solver must meet.

\subsection{Delay-Domain PSL}
Let \(A(\tau)=\sum_k P_k e^{j2\pi f_k\tau}\) and \(A(0)=\sum_k P_k\). For a delay set \(\mathcal{T}\) outside the mainlobe exclusion \(\lvert\tau\rvert\ge 1/B\),
\begin{equation}
\mathrm{PSL}_{\mathrm{dB}}(\mathcal{T})=20\log_{10}\max_{\tau\in\mathcal{T}}\frac{\lvert A(\tau)\rvert}{A(0)}.
\end{equation}
Writing \(\rho=10^{\mathrm{PSL}_{\max}/20}\) and \(A(\tau_m)=C_m(P)+j S_m(P)\), each grid point yields the SOC
\begin{equation}
\label{eq:soc}
\bigl\lVert \bigl(C_m(P),\,S_m(P)\bigr)\bigr\rVert_2 \le \rho\sum_{k} P_k.
\end{equation}
 An independent validation grid \(\mathcal{T}_{\mathrm{val}}\) that is denser than the optimisation grid \(\mathcal{T}_{\mathrm{opt}}\) (\(32\times\) versus \(4\times\) oversampling of the unambiguous delay axis). A primal with \(\mathrm{PSL}(\mathcal{T}_{\mathrm{opt}})\le\mathrm{PSL}_{\max}\) but \(\mathrm{PSL}(\mathcal{T}_{\mathrm{val}})>\mathrm{PSL}_{\max}\) is a dense-grid \emph{violation}, not PSL-feasible.

\section{Fair Targets and Proposed Allocation}
\label{sec:method}

\subsection{Common Physical Requirement}
Let \(J_{\max}\) be the maximum of \(J_\tau^{\mathrm{unk}}\) under~\eqref{eq:box}. Every compared method is given
\begin{equation}
\Gamma_J=\gamma J_{\max},\qquad \gamma\in(0,1],
\end{equation}
corresponding to a target range RMSE \(\mathrm{RMSE}_R=(c/2)\Gamma_J^{-1/2}\). When PSL is active, \(\mathrm{PSL}_{\max}\) is the dense-grid PSL of the uniform spectrum, so the request is attainable. The conventional solver is \emph{not} given \(G(P)\). It receives the mapped linear threshold \(\Gamma_S=\Gamma_J/C_\beta\), i.e., it is allowed to believe that \(S_2(P)\ge\Gamma_S\) enforces \(J_\tau^{\mathrm{known}}\ge\Gamma_J\).

\subsection{Conventional \(S_2\) Program}
\begin{subequations}
\label{eq:s2}
\begin{align}
\max_{P}\quad & R(P) \\
\mathrm{s.t.}\quad & S_2(P)\ge\Gamma_S, \quad \text{\eqref{eq:box}},
\end{align}
\end{subequations}
and, when labelled ``\(S_2\)+PSL'', the SOC family~\eqref{eq:soc} on \(\mathcal{T}_{\mathrm{opt}}\). This is the program a designer  if they treated the known-amplitude CRB as the ranging metric.

\subsection{Proposed Method}
The proposed max-rate program is
\begin{subequations}
\label{eq:prop}
\begin{align}
\max_{P}\quad & R(P) \\
\mathrm{s.t.}\quad & G(P)\ge\Gamma_J/C_\beta, \label{eq:Gcon}\\
& \text{SOCs~\eqref{eq:soc} on a delay set \(\mathcal{T}\)}, \quad \text{\eqref{eq:box}}.
\end{align}
\end{subequations}
Constraint~\eqref{eq:Gcon} is convex. The delay set is generated by Algorithm~\ref{alg:cp}. Impossible \((\Gamma_J,\mathrm{PSL}_{\max})\) pairs remain infeasible; they are not relaxed. A primal that satisfies only \(\mathcal{T}_{\mathrm{opt}}\) is never flagged dense-PSL feasible.

The outer loop is cheap on the reported instances (mean \(1.05\) iterations at \(N=200\)). Each iteration re-solves the same SOC program with one added cone. It certifies the dense validation grid, not continuous-delay PSL. A sampled-grid primal is never reported as dense-PSL feasible.

\begin{algorithm}[t]
\caption{Cutting-plane dense-grid PSL}
\label{alg:cp}
\begin{algorithmic}[1]
\INPUT system, \(\Gamma_J\), \(\mathrm{PSL}_{\max}\), \(\mathcal{T}_{\mathrm{opt}}\), \(\mathcal{T}_{\mathrm{val}}\), tolerance \(\delta\), iteration cap \(I_{\max}\)
\State \(\mathcal{T}\gets\mathcal{T}_{\mathrm{opt}}\)
\For{\(i=1\) to \(I_{\max}\)}
  \State Solve~\eqref{eq:prop} on \(\mathcal{T}\). If infeasible and \(i=1\), \Return infeasible.
  \State \(p\gets\mathrm{PSL}_{\mathrm{dB}}(\mathcal{T}_{\mathrm{val}})\) of the returned \(P^\star\)
  \If{\(p\le \mathrm{PSL}_{\max}+\delta\)} \Return \(P^\star\) (dense-PSL satisfied)
  \EndIf
  \State \(\tau^\star\gets\) worst-sidelobe delay on \(\mathcal{T}_{\mathrm{val}}\)
  \State \(\mathcal{T}\gets\mathcal{T}\cup\{\tau^\star,-\tau^\star\}\)
\EndFor
\State \Return last primal with \texttt{dense\_psl\_satisfied}=\textbf{false}
\end{algorithmic}
\end{algorithm}

\subsection{Independent Evaluator}
For every returned \(P\), regardless of solver, we recompute \(J_\tau^{\mathrm{unk}}\), \(J_\tau^{\mathrm{known}}\), \(\varepsilon_J\), \(\lvert\bar f_P\rvert\), rate, EE, and \(\mathrm{PSL}(\mathcal{T}_{\mathrm{val}})\) from the physics model~\eqref{eq:yk}--\eqref{eq:soc}. A solver extra-flag of ``dense-PSL satisfied'' cannot override an independent dense-grid miss. \emph{False ranging-feasibility} means the conventional solver claims \(S_2(P)\ge\Gamma_S\) while \(J_\tau^{\mathrm{unk}}<\Gamma_J\) beyond solver tolerance. \emph{Material} false feasibility uses a \(1\%\) relative FIM shortfall, \(J_\tau^{\mathrm{unk}}<0.99\Gamma_J\). Exact-EFIM methods can be false-feasible only through solver tolerance, because they constrain the evaluated metric.

Compared internal methods: uniform power; communication-optimal water-filling~\cite{HuangICC2023}; conventional \(S_2\)~\eqref{eq:s2}; conventional \(S_2\)+sampled PSL; exact EFIM without PSL; exact EFIM+sampled PSL; and Algorithm~\ref{alg:cp} (proposed).

\section{Numerical Results}
\label{sec:results}

Table~\ref{tab:param} lists the default physics. Unless noted, \(\Gamma_J=0.5 J_{\max}\) and \(\mathrm{PSL}_{\max}\) is the dense-grid PSL of the uniform spectrum (about \(-13.3\,\mathrm{dB}\)). Natural channels are exponential-PDP TDL. All metrics below are independent-evaluator outputs, not solver duals.

\begin{table}[!tbp]
\caption{Simulation Parameters}
\label{tab:param}
\centering
\begin{tabular}{@{}lc@{}}
\toprule
Parameter & Value \\
\midrule
Subcarriers \(K\) / spacing \(\Delta f\) & \(64\) / \(15\,\mathrm{kHz}\) \\
Occupied bandwidth \(B=K\Delta f\) & \(0.96\,\mathrm{MHz}\) \\
Carrier / power budget & \(3.5\,\mathrm{GHz}\) / \(1\,\mathrm{W}\) \\
Peak factor / \(P_{\mathrm{peak}}\) & \(4\) / \(62.5\,\mathrm{mW}\) \\
Noise PSD / noise figure & \(-174\,\mathrm{dBm/Hz}\) / \(7\,\mathrm{dB}\) \\
Path loss / symbols \(N\) & \(120\,\mathrm{dB}\) / \(1\) \\
TDL \(\tau_{\mathrm{rms}}\) / tap spacing & \(300\,\mathrm{ns}\) / \(50\,\mathrm{ns}\) \\
Ranging target & \(\Gamma_J=0.5 J_{\max}\) \\
PSL opt.\ / validation oversampling & \(4\times\) / \(32\times\) \\
PSL tolerance / cut cap & \(0.25\,\mathrm{dB}\) / \(20\) \\
\bottomrule
\end{tabular}
\end{table}

\subsection{Natural TDL Channels}
\begin{figure*}[!t]
\centering
\includegraphics[width=0.46\textwidth]{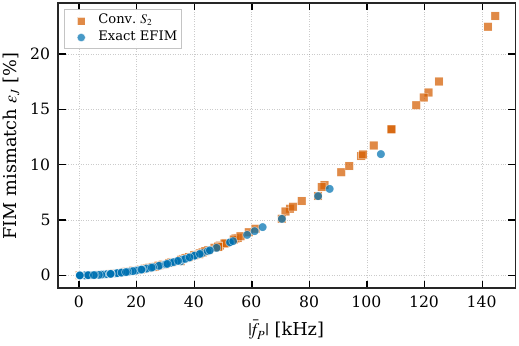}%
\hfill
\includegraphics[width=0.46\textwidth]{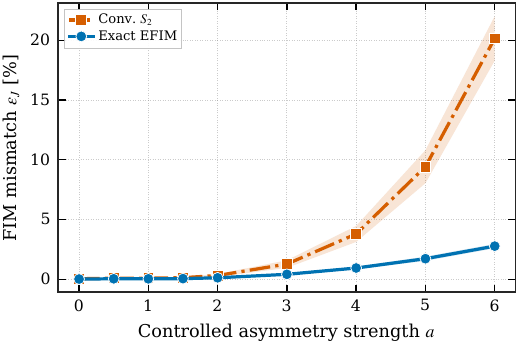}
\caption{Mismatch \(\varepsilon_J\).
(Left)~Natural TDL, \(N=500\): conventional \(S_2\) mean \(0.73\%\) (median \(0.012\%\)).
(Right)~Controlled logistic tilt (not 3GPP), \(40\) draws per \(a\): mean \(\varepsilon_J\) from \(0.04\%\) at \(a=0\) to \(20\%\) at \(a=6\).}
\label{fig:mismatch}
\end{figure*}

Over \(500\) realisations (Fig.~\ref{fig:mismatch}, left), conventional \(S_2\) allocations have mean \(\varepsilon_J=0.734\%\) (median \(0.012\%\), \(95\%\) CI \([0.51,0.96]\), p95 \(3.32\%\), max \(23.5\%\)). Mismatch exceeds \(1/2/5/10\%\) in \(12.2/7.8/4.2/2.2\%\) of draws. It tracks \(\lvert\bar f_P\rvert\) (Pearson \(r=0.92\), Spearman \(\rho=1\)). Indoor exponential TDL is frequency-selective but not strongly sign-tilted, so the typical mismatch is sub-percent; the tail is where \(S_2\) is dangerous.

\begin{table}[!tbp]
\caption{Natural TDL Monte Carlo (\(N=500\), \(\Gamma_J=0.5 J_{\max}\))}
\label{tab:mc}
\centering
\setlength{\tabcolsep}{3pt}
\begin{tabular}{@{}lcccc@{}}
\toprule
Method & Rate & Phys.\ & Dense & \(\varepsilon_J\) \\
 & [Mbit/s] & feas. & PSL feas. & [\%] \\
\midrule
Uniform & \(4.84\) & \(0\%\) & \(100\%\) & \(0\) \\
Water-filling & \(4.85\) & \(2.4\%\) & \(78.6\%\) & \(0.77\) \\
Conv.\ \(S_2\) & \(4.83\) & \(12.0\%\) & \(0\%\) & \(0.73\) \\
Conv.\ \(S_2\)+PSL & \(4.81\) & \(10.4\%\) & \(96.0\%\) & \(0.62\) \\
Exact EFIM & \(4.83\) & \(100\%\) & \(0\%\) & \(0.26\) \\
Exact+sampled PSL & \(4.81\) & \(100\%\) & \(97.6\%\) & \(0.09\) \\
Proposed (Alg.~\ref{alg:cp}) & \(4.81\) & \(100\%\) & \(100\%\) & \(0.09\) \\
\bottomrule
\end{tabular}
\end{table}

Table~\ref{tab:mc} summarises the same \(500\) channels. Read it by the feasibility columns, not by rate. Uniform has the best dense-PSL number and the worst ranging number: a flat spectrum meets the uniform-spectrum PSL request by construction and fails \(\Gamma_J=0.5 J_{\max}\). Water-filling maximises rate and almost never meets ranging (\(2.4\%\)). Conventional \(S_2\) raises physical ranging feasibility only to \(12.0\%\) because it enforces the wrong metric adding sampled PSL does not fix that (\(10.4\%\)). Exact EFIM without PSL is the dual mistake: \(100\%\) ranging and \(0\%\) dense PSL, because a sensing-heavy spectrum is edge-loaded. Sampled PSL on exact EFIM reaches \(97.6\%\) dense feasibility; Algorithm~\ref{alg:cp} closes the remaining \(2.4\%\). Conventional \(S_2\) and exact EFIM have the same mean rate to two decimals (\(4.833\,\mathrm{Mbit/s}\)); paired \(\Delta R=0.028\%\) (median \(3.5\times 10^{-4}\%\), \(95\%\) CI \([0.019,0.037]\)). Holding \(\Delta f\) fixed so that \(B=K\Delta f\) scales, mean conventional \(\varepsilon_J\) remains the same sign at \(K=64/128/256\) (\(1.09/0.74/0.93\%\)); \(K=256\) was run without PSL SOCs.

\subsection{Controlled Spectral Tilt}
A logistic spectral-gain tilt of strength \(a\) isolates the mechanism (Fig.~\ref{fig:mismatch}, right). Mean conventional \(\varepsilon_J\) grows from \(0.044\%\) at \(a=0\) to \(20.2\%\) at \(a=6\) (\(40\) draws per level). This panel is an existence proof that centroid displacement \emph{can} make \(S_2\) badly optimistic.

\subsection{False Ranging Feasibility}
\begin{figure}[!tbp]
\centering
\includegraphics[width=0.94\columnwidth]{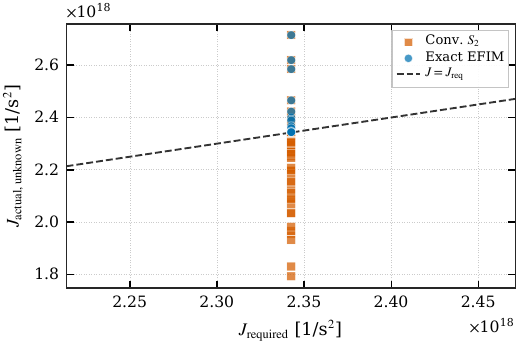}
\caption{Independent \(J_\tau^{\mathrm{unk}}\) versus \(\Gamma_J\) (\(N=500\)). Conventional \(S_2\): \(11.2\%\) material (\(>1\%\) shortfall) false ranging-feasibility and \(88\%\) solver-tolerance misses. Exact EFIM: \(0\%\).}
\label{fig:scatter}
\end{figure}
Fig.~\ref{fig:scatter} scatters \(J_\tau^{\mathrm{unk}}\) against \(\Gamma_J\). Conventional \(S_2\) claims feasibility whenever \(S_2\ge\Gamma_S\). Because \(S_2\) is typically active and \(G<S_2\), \(88\%\) of those claims miss \(\Gamma_J\) within solver tolerance. Most misses are tiny.  material rate: \(11.2\%\) fall short of \(\Gamma_J\) by more than \(1\%\). Exact EFIM: \(0\%\).

\subsection{Dense-Grid PSL}
\begin{figure}[!tbp]
\centering
\includegraphics[width=0.94\columnwidth]{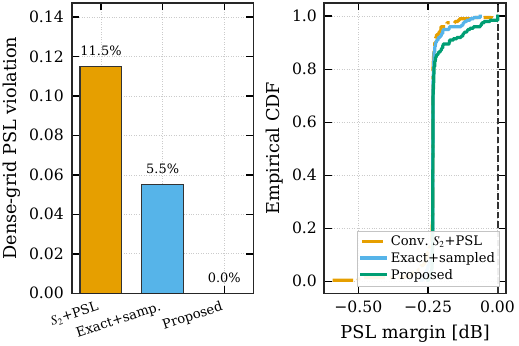}
\caption{Dense-grid PSL, \(N=200\). Sampled-SOC violation: \(5.5\%\) (exact EFIM), \(11.5\%\) (conv.\ \(S_2\)+PSL). Cutting-plane residual: \(0\%\) (mean \(1.05\) iterations, \(0.55\,\mathrm{s}\)).}
\label{fig:psl}
\end{figure}
On \(200\) TDL channels (Fig.~\ref{fig:psl}), sampled SOCs are necessary but not sufficient. Conventional \(S_2\)+PSL violates the independent dense grid in \(11.5\%\) of solves  exact EFIM+sampled PSL in \(5.5\%\); Algorithm~\ref{alg:cp} in \(0\%\), with mean \(1.05\) iterations and \(0.55\,\mathrm{s}\). The loop is an inner approximation of continuous delay, not a certificate on \(\mathbb{R}\).

\subsection{Rate--Ranging Tradeoff}
\begin{figure}[!tbp]
\centering
\includegraphics[width=0.94\columnwidth]{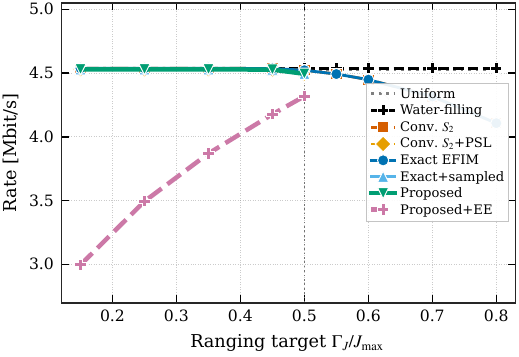}
\caption{Rate versus a common unknown-amplitude ranging target \(\Gamma_J/J_{\max}\) (\(12\) TDL channels, mean rate). Conventional \(S_2\) and exact EFIM nearly overlap in rate. PSL methods are infeasible at high \(\Gamma_J\); the proposed method is dense-PSL feasible on \(\ge 50\%\) of channels up to \(\Gamma_J/J_{\max}\approx 0.5\) (dotted line).}
\label{fig:frontier}
\end{figure}
Fig.~\ref{fig:frontier} sweeps \(\gamma=\Gamma_J/J_{\max}\) on twelve TDL channels. Water-filling does not satisfy tight ranging. Conventional \(S_2\) and exact EFIM nearly overlap in rate, consistent with \(\Delta R\approx 0\): replacing \(S_2\) by \(G\) is almost free in rate and expensive only in the interpretation of feasibility. PSL is the constraint that costs a small amount of rate (\(\approx 4.83\to 4.81\,\mathrm{Mbit/s}\)); PSL-constrained methods turn infeasible as \(\Gamma_J\) grows because edge-heavy spectra raise sidelobes. The proposed method remains dense-PSL feasible on at least half of the channels up to \(\gamma\approx 0.5\). Under the same constraints, Dinkelbach EE changes EE by \(+27.9\%\) and rate by \(-16.6\%\) relative to max-rate that is a solver diagnostic, and it is omitted from the \(N=500\) catalog.
 The results show that it is an upper bound on unknown-amplitude delay information, tight on typical exponential TDL and loose when the spectrum is asymmetric. It is only partially supported by natural channels and it \(S_2\) is a good typical-case proxy and a bad tail proxy. The fair comparison is internal every method in Table~\ref{tab:mc} is scored by the same evaluator on the same channels, \(\Gamma_J\), and PSL grid.

\section{Conclusion}
\label{sec:conc}

When complex reflectivity is unknown, uncentered \(S_2\) is an optimistic proxy for OFDM delay information on spectrally asymmetric allocations. On indoor exponential TDL the typical mismatch is small (mean \(0.73\%\)); it is large under controlled tilt and in a TDL tail (max \(23\%\)). Constraining the exact EFIM removes material false ranging-feasibility (\(11.2\%\to 0\%\)) at a mean rate cost of \(0.028\%\). Sampled PSL SOCs still miss dense-grid peaks (\(5.5\%\) at \(N=200\)); a cutting-plane repair restores dense-grid feasibility on every reported instance. Checking \(G(P)\) on a returned waveform is a few sums; checking a dense delay grid for PSL is a different, more expensive error. Both checks belong in the evaluator, not only in the solver. Limitations consist of a single user, a single point target, no clutter, and an inner rather than continuous PSL certificate. Future work is delay spreads and multi-user loading that produce natural spectral tilt.

\FloatBarrier
\bibliographystyle{IEEEtran}
\bibliography{refs}

\end{document}